\documentclass[11pt]{article}
\usepackage[T1]{fontenc}
\usepackage{lmodern}
\usepackage[margin=1in]{geometry}
\usepackage{amsmath,amssymb}
\usepackage{booktabs}
\usepackage{xcolor}
\usepackage{xurl}
\definecolor{linkblue}{RGB}{24, 68, 128}
\usepackage[colorlinks=true, linkcolor=linkblue, citecolor=linkblue, urlcolor=linkblue]{hyperref}
\hypersetup{pdftitle={Small Language Models for Verified OpenQASM State Preparation}, pdfauthor={Juhani Merilehto}}

\title{Small Language Models for Verified OpenQASM State Preparation}
\author{Juhani Merilehto\\
\small Faculty of Technology, University of Turku\\
\small School of Management, University of Vaasa\\
\small Faculty of Information Technology, University of Jyv\"askyl\"a\\
\small \texttt{merilehto@pm.me}}
\date{9 December 2026}

\newcommand{\ket}[1]{\lvert #1\rangle}
\newcommand{\qasm}{OpenQASM 2.0}

\begin{document}
\maketitle

\begin{abstract}
We study direct generation of complete \qasm{} programs for three families of states on two to five qubits. Three 124-million-parameter language models, trained from random initialization, each specialize in a single family. A deterministic router admits explicitly specified requests, and a simulator checks the first generated circuit against the requested state up to global phase. The released models generated 383 correct first circuits for 384 exact-format requests across two sealed panels. The verifier withheld the sole incorrect circuit. On a public panel, the specialist and deterministic pipelines each solved all 24 cases with identical instruction counts and held six off-contract requests. In a separate paired pilot using a frozen Qwen3.5-9B normalizer and simulated review for free-form inputs, the system delivered 18/18 exact-format requests and 10/18 Gemini-assisted paraphrases under the applicable delivery policies. All ten assisted prompts that reached a specialist yielded correct first circuits. We release the checkpoints, final-continuation data, public questions, raw outputs, and runnable harness.
\end{abstract}

\section{Introduction}

Quantum code generation combines interpretation of a request with numerical correctness. A program can parse, allocate the requested register, and still prepare the wrong state. State preparation makes this distinction directly testable. Our single-completion protocol follows the execution-based evaluation approach of HumanEval~\cite{humaneval}, with a numerical state check as the functional test. State preparation also offers a strong deterministic comparison for structured requests since the input can specify all mathematical quantities needed to construct a circuit, providing a controlled diagnostic testbed that separates circuit-synthesis fidelity from front-end semantic parsing.

We study how well small, randomly initialized language models learn to construct circuits for three fixed families. We measure the first raw completion, compare it with a direct construction on the same input, and account for delivery decisions. The paper's central question is how much of the observed reliability depends on the circuit family, the input format, and the verifier. We report the exact-format and free-form conditions at their respective denominators.

\section{Task and system}

\paragraph{State families.}
Every target starts in the all-zero state and requests a complete unmeasured \qasm{} program with \texttt{qelib1.inc}~\cite{openqasm}. The product families cover two or three qubits. The real family gives \(\cos(\theta_j/2)\ket{0}+\sin(\theta_j/2)\ket{1}\) on wire \(j\). The equatorial family gives \((\ket{0}+e^{i\phi_j}\ket{1})/\sqrt{2}\). Requests assign one signed radian value per wire, require at least one nonzero entry, and accept nonzero magnitudes from 0.110001 to 2.899999 with up to six decimal places. The two-branch family covers two to five qubits and specifies \((\ket{a}+e^{i\phi}\ket{b})/\sqrt{2}\) for an ordered pair of basis labels \((a,b)\), with equal magnitudes and the phase of the second branch relative to the first. The two labels differ on at least two wires and share no one bits. Qubit zero is the rightmost bit of a printed basis label. The contract accepts zero and the phase anchors \(\pi/2\), \(\pi\), and \(-\pi/2\), as well as decimal phases in the same nonzero magnitude range.

\paragraph{Models and training.}
Each specialist is a GPT-2-style causal decoder with 124,428,416 parameters, 12 layers, a hidden size of 896, 14 attention heads, a feed-forward width of 3,584, and a context window of 8,192 positions. The decoders were trained from random initialization and use a project-trained 1,497-token byte-level byte-pair encoding tokenizer~\cite{gpt2}. The final continuations started from earlier checkpoints in each family's lineage using a fresh AdamW optimizer (\(\beta_1=0.9\), \(\beta_2=0.95\), \(\epsilon=10^{-8}\), weight decay \(0.1\) on the decay group and \(0\) on the exempt group) with an effective batch size of 16 (eight microbatches of two). The product continuations used 200 updates of linear warmup to \(5\times 10^{-5}\) followed by cosine decay to \(5\times 10^{-6}\); the two-branch continuation used 250 updates of linear warmup to \(2\times 10^{-6}\) followed by cosine decay to \(2\times 10^{-7}\). Table~\ref{tab:training} describes the published training slices, where \emph{Candidate} is the chronological fit identifier within each family's sequential lineage (covering eight real-product, three equatorial, and 21 two-branch iterations, including rejected fits). The product candidates met a frozen per-panel selection rule (at least 398/400 correct requests and 198/200 targets correct in both views); the two-branch candidate was accepted at measured performance after missing a zero-error gate. Each training row pairs an English prompt with a deterministic family-specific reference circuit: nonzero \texttt{ry} rotations for real products, \texttt{h} with nonzero \texttt{u1} for equatorial products, and an equivalent two-branch construction that places \texttt{u1} before the controlled-X fan-out, with varied wire presentation and prompt wording. The release includes the final draw order; earlier parent weights and the full training lineage remain outside the public snapshot.

\begin{table}[htbp]
\centering
\caption{Final training continuations of the released specialists.}
\label{tab:training}
\begin{tabular}{lrrr}
\toprule
Family & Candidate & Updates & Draws \\
\midrule
Real product & 8 & 4,000 & 64,000 \\
Equatorial product & 3 & 3,000 & 48,000 \\
Equal-weight two-branch & 21 & 10,000 & 160,000 \\
\bottomrule
\end{tabular}
\end{table}

\paragraph{Admission and verification.}
The router matches the entire request against the supported grammar and renders the recognized state fields in the appropriate model's input wording. The model generates the complete program and chooses its own gates, order, wires, and parameters. The released runtime runs on an AMD Ryzen~9 5950X CPU and an NVIDIA GeForce RTX~4070 GPU (12\,GB VRAM) under Windows with Python~3.12.14, PyTorch~2.8.0+cu128, Transformers~4.56.2, Tokenizers~0.22.2, Safetensors~0.6.2, NumPy~2.5.3, and Qiskit~2.5.2, using native greedy FP32 CUDA decoding (eager attention, TF32 disabled, batches of up to four). Generation ceilings are 256 tokens for either product model and 4,096 for the two-branch model (an inherited limit qualified under forced-length testing; archived public outputs were at most 70 token IDs for real products and 91 for equatorial and two-branch targets). Each admitted request receives one attempt. A separate verifier checks source and include constraints, parses the original program with \texttt{qiskit.qasm2.loads(..., strict=True)} (accepting \texttt{u1}, \texttt{rz}, \texttt{z}, \texttt{s}, \texttt{sdg}, \texttt{t}, and \texttt{tdg} from \texttt{qelib1.inc}), simulates the zero-input state with Qiskit's \texttt{Statevector.from\_instruction} method, and compares it against a NumPy analytical target. After global-phase alignment on the largest-magnitude target component, we require a maximum absolute amplitude error of at most \(10^{-8}\). The harness returns a verified circuit unchanged and withholds an incorrect or incomplete response.

\section{Evaluation}

\paragraph{Frozen exact-format panels.}
Two sealed panels contain 192 in-scope requests each, with 64 per family. The public reproducibility panel contains 24 distinct state targets, eight per family, and six additional off-contract controls. Public targets were fixed before generation and checked for state-key overlap against the training files enumerated by the final specialist run plans (9 real-product, 3 equatorial-product, and 17 two-branch \texttt{train.jsonl} files, covering the 272,000 released rows and recorded earlier specialist data), as well as exact prompt overlap and numerical target overlap up to global phase against ten archived evaluation panels; earlier shared scratch corpora outside that list fall outside the audit. The public scorer compares each raw program to a separately stored analytical target. An incorrect circuit remains a raw model error when the verifier withholds it. A correct hold requires the absence of a circuit and specialist call. We publish aggregate counts and hashes for the sealed panels and keep their case-level data private. To stress-test the admission and verification boundaries separately, we also evaluate two deterministic control suites: 1,536 off-contract input mutations (eight mutations applied to each of 192 exact-format requests: adding an extra gate, requesting measurement, prepending unrelated context, requesting a second output format, inserting a zero-width space inside a keyword, changing the register width to six, altering the family formula, or duplicating the request) and 1,337 corrupted outputs (seven corruptions applied to each of 191 verified first responses: appending a state-changing gate, increasing the register width, adding measurement and classical storage, wrapping the program in a Markdown fence, replacing the standard include, or altering response metadata to signal a token-budget stop or invalid native encoding).

\paragraph{Deterministic comparison.}
The baseline uses the same exact-format parser and emits gates from \{\texttt{ry}, \texttt{h}, \texttt{u1}, \texttt{cx}, \texttt{x}\}. For a real product, it applies the requested nonzero \(R_y\) rotations. For an equatorial product, each wire receives a Hadamard and, for a nonzero phase, a \texttt{u1} phase gate. For a two-branch state, the baseline creates an equal superposition on one differing wire, applies a controlled-X from that wire to every other differing wire, and sets the branch bits and relative phase (\texttt{u1} at the end of the circuit). For Hamming distance \(h\) between the branches, this construction uses \(h-1\) controlled-X gates and no ancillas. A branch swap changes the sign convention for the relative phase. This is a restricted two-sparse preparation, where each state has two nonzero computational-basis amplitudes~\cite{gleinig2021,zhang2022}. The baseline uses only fields parsed from the prompt. Analytical targets are available to the scorer only. Both methods use the same state comparison. We count parsed circuit instructions before transpilation (\texttt{len(circuit.data)}), which excludes headers and register declarations; because neither method produced barriers or measurements on the 24 public cases, the reported counts consist entirely of gate instructions.

\paragraph{Timing.}
The deterministic measurements use 31 warm serial CPU observations per admitted public request. We report medians across the per-request medians. Archived model timing measures elapsed time from the start of each native GPU batch of up to four requests to a recorded completion. It excludes loading and final verification. The worker's separate wall-time record runs from before process launch to observed launcher and worker exit, covering startup, checkpoint checks and loading, inference, and writing raw responses across all 24 admitted public requests (with final verification running after worker exit). The timing scopes differ and we report them individually.

\section{Results}

\begin{table}[htbp]
\centering
\caption{First-response correctness and delivery on the exact-format panels. Hold controls have their own denominator. The two sealed rows are distinct panels. Dashes (--) indicate that the sealed panels contain no hold controls.}
\label{tab:outcomes}
\begin{tabular}{lrrr}
\toprule
Condition & Correct first circuit & Verified delivery & Correct holds \\
\midrule
Sealed exact format, initial & 191/192 & 191/192 & -- \\
Sealed exact format, follow-up & 192/192 & 192/192 & -- \\
Public specialists & 24/24 & 24/24 & 6/6 \\
Public deterministic baseline & 24/24 & 24/24 & 6/6 \\
\bottomrule
\end{tabular}
\end{table}

Table~\ref{tab:outcomes} summarizes the exact-format panels. The specialists produced 383 correct first circuits across the 384 sealed exact-format cases. The only miss was a real-product circuit with valid syntax, register, and rotation wires, but an incorrect magnitude on one \texttt{ry} parameter (absolute angle error \(\approx 0.00565\,\mathrm{rad}\), yielding a maximum amplitude discrepancy of \(2.16\times 10^{-3}\) after global-phase alignment). Verification withheld it based on the state discrepancy. The independent public panel produced a tie between the specialists and the deterministic baseline. They matched on all 24 first outputs' correctness judgments and had identical instruction counts case by case. The mean was 4.125 instructions overall, with means of 2.50, 5.00, and 4.875 for the real, equatorial, and two-branch families.

On the public panel, the deterministic path took a median \(51.75\,\mu\mathrm{s}\) to admit a request and construct its circuit, and \(575.65\,\mu\mathrm{s}\) for the separate verification step. The archived GPU completion elapsed time had a median of \(1.549\,\mathrm{s}\) and a 95th percentile of \(2.250\,\mathrm{s}\) across the 24 requests under its batch timing definition. The worker's separate wall-time record covering startup, loading, and inference for all 24 admitted public requests was \(50.240\,\mathrm{s}\).

Separate controls exercised the delivery boundary. The harness held all 1,536 tested off-contract input mutations. The verifier blocked all 1,337 tested output corruptions. These controls assess the tested boundary conditions.

\section{Wording and normalization}

The released exact-format path uses a deterministic parser. The research workflow also tested a frozen Qwen3.5-9B normalizer from the Qwen model family~\cite{qwen3,qwen35}, using the \texttt{Q4\_K\_M} package with manifest fingerprint beginning \texttt{56671c2ab938}~\cite{ollamaqwen35}. The synthetic mixed panel ran on Ollama~0.40.17. The normalizer outputs an EOS-terminated JSON object (at most 1,024 characters, exact schema) proposing either a typed state specification or a \texttt{CLARIFY}/\texttt{UNSUPPORTED} hold. Valid typed proposals then pass a source-agreement gate that enforces a 4,096-character limit, rejects regex-detected off-contract requests (extra gates, measurement, ancillas, alternative formats, incompatible bit order, or reversed real-product formulas), requires a radian-unit term and wire mentions for products, and requires a full-source template match with an allowed rightmost-bit clause for two-branch requests. Keeping the same downstream specialists, we evaluated a 96-request synthetic mixed panel built with a fixed seed: 36 distinct targets rendered in both exact-format and templated free-form views, plus 24 fixed control fixtures (12 clarification and 12 unsupported cases). The panel yielded 36/36 correct complete circuits for exact-format requests and 23/36 for valid free-form requests (6/6 real product, 6/6 equatorial product, and 11/24 two-branch). All 24 additional ambiguity and unsupported controls were held. The simulated reviewer checked proposals against predefined intent, so these results measure the tested review policy under that assumption.

\paragraph{Gemini-assisted wording pilot.}
The submitter supplied two batches of paraphrases for project-provided briefs and reported using Gemini 4 Neon for wording assistance~\cite{geminineon}. We retained the exact submitted text. The batches supply one alternative prompt for each of 18 state targets, six per family, and six additional controls. Each valid prompt is paired with an exact-format request for the same target. We reviewed the submitted prompts against their assigned briefs and froze all 42 requests before inference. The pilot ran on Ollama~0.40.21 with the same model digest, system instruction, and decoding options as the synthetic mixed panel. It receives one call per request outside the automatic grammar. Source-based review eligibility is applied to its typed proposal. The offline experiment generates one first circuit per automatic or review-eligible dispatch. After inference, simulated review credits a proposed state when it preserves the independently specified target. The end-to-end denominator includes supported requests that were held. The benchmark measures Gemini-assisted paraphrasing of supplied briefs. Independent human confirmation is pending.

\begin{table}[htbp]
\centering
\caption{Paired wording results for in-scope requests. Exact-format deliveries use automatic admission. Gemini-assisted deliveries use simulated review. Proposal correctness is measured before the source-agreement gate.}
\label{tab:wording}
\small
\begin{tabular}{lrrrr}
\toprule
& Exact format & \multicolumn{3}{c}{Gemini-assisted wording} \\
\cmidrule(lr){3-5}
Family & Delivered & Correct proposal & Review-eligible & Delivered \\
\midrule
Real product & 6/6 & 5/6 & 5/6 & 5/6 \\
Equatorial product & 6/6 & 5/6 & 5/6 & 5/6 \\
Equal-weight two-branch & 6/6 & 1/6 & 0/6 & 0/6 \\
\midrule
Total & 18/18 & 11/18 & 10/18 & 10/18 \\
\bottomrule
\end{tabular}
\end{table}

Ten target pairs yielded a verified circuit in both views and eight yielded one only in the exact-format view (exact two-sided McNemar test on the eight discordant pairs, \(p = 2 \times 2^{-8} = 0.0078\)). All seven supported assisted requests without a correct proposal stopped before simulated review or specialist inference: the normalizer abstained with well-formed \texttt{UNSUPPORTED} responses on six cases (all five missed two-branch requests and one real-product request) and \texttt{CLARIFY} on one equatorial request. The source-agreement gate separately held the one correct two-branch proposal because it did not recognize the source's statement of bit order. The ten attempts from assisted requests all produced correct first circuits and were delivered unchanged. All six assisted controls were withheld without calling a circuit specialist. The normalizer's control label matched the expected clarification or unsupported category on three of six cases. There were zero incorrect deliveries. These counts locate the assisted delivery shortfall in interpretation and admission on this panel.

Selective prediction distinguishes coverage, the fraction of inputs receiving an output, from risk among the outputs delivered~\cite{selective}. On supported requests, the exact-format path delivered 18/18 with 0/18 incorrect deliveries. The assisted path delivered 10/18 with 0/10 incorrect deliveries under simulated review. The zero incorrect deliveries are an observed count under simulated review with access to the analytical target. Measuring error under deployed human review requires a separate evaluation.

\section{Related work}

\paragraph{Classical circuit construction.}
Uniformly controlled rotations and quantum multiplexors give exact constructions with \(\mathcal{O}(2^n)\) CNOT count for generic \(n\)-qubit states~\cite{mottonen2005,shende2006}. Sparse preparation exploits the support size \(s\). Gleinig and Hoefler give an \(\mathcal{O}(ns)\)-size construction~\cite{gleinig2021}, and Zhang et al.\ study optimal depth with ancillary qubits~\cite{zhang2022}. The two-branch baseline here uses simple controlled-X fan-out for the stated support and reports instruction counts.

\paragraph{Generative circuit synthesis.}
F\"urrutter et al.\ use text-conditioned diffusion for entanglement generation and unitary compilation~\cite{furrutter2024}. KetGPT generates OpenQASM circuits for dataset augmentation and evaluates their realism with a classifier, alongside execution and manual checks~\cite{ketgpt}. The generative quantum eigensolver uses a transformer to propose circuits for ground-state search under an energy objective~\cite{gqe}. Our task pairs explicit state descriptions with complete OpenQASM programs and checks each first circuit against the requested amplitudes.

\paragraph{Quantum coding systems and benchmarks.}
Qiskit Code Assistant adapts language models for the Qiskit Python SDK~\cite{qiskitassistant}. Qiskit HumanEval uses tests for curated Qiskit coding tasks~\cite{qiskithe}. QCoder adds simulator feedback to contest-derived quantum programming problems~\cite{qcoder}. QCircuitBench organizes quantum algorithm design across problem families and provides automatic circuit verification~\cite{qcircuit}. OpenQASM 3 extends the assembly interface with richer control flow, timing, and pulse-level features~\cite{openqasm3}. QASM-Eval v2 evaluates those hardware-facing features on 1,200 test tasks with automatic checks of syntax, measurement distributions, and timelines~\cite{qasmeval}. The evaluation here uses straight-line \qasm{} state preparation and ideal state-vector comparison.

\section{Discussion and limitations}

Pairing fixes the requested state across the two views. The comparison varies both the wording and the admission path, so the delivery gap is a property of the end-to-end system. The stage counts localize the observed misses to interpretation and admission. On the 24 public exact-format requests, the deterministic constructor and the specialists tied on correctness. The measured CPU admission-and-construction time was much shorter than the elapsed GPU time from batch start to completion. The timing scopes differ as described above. The paired constructor comparison was limited to the public panel. Furthermore, only one 4-bit quantized normalizer (\texttt{Q4\_K\_M}) was tested, and the simulated reviewer assumes oracle target knowledge, so independent human-authored prompts and human review remain necessary to measure deployed coverage and risk.

The evaluation covers bounded ideal state preparation on small registers. Arbitrary-input unitary equivalence and hardware behavior require separate evaluations. The models were selected within their respective training lineages. Estimating the effect of specialization would require a separately trained pooled model with matched data and compute.

\section{Conclusion}

Direct construction is a strong baseline when a request provides every state parameter in a form a parser can recover. In that setting, the three small models closely matched the expected circuit behavior, including the deterministic baseline's instruction counts on the public panel. The paired pilot shows the cost of expanding the accepted wording: the normalizer and admission gate limited coverage even when the circuit specialists generated correct answers on every assisted request they received. Evaluations of these systems should report both conditional circuit correctness and end-to-end delivery across all in-scope requests.

\paragraph{Artifact availability.}
The \href{https://github.com/juhanimerilehto/exact-circuit-specialists/releases/tag/v1.0.0}{versioned GitHub release} pins the harness, evaluator, and checkpoints, and includes the \href{https://github.com/juhanimerilehto/exact-circuit-specialists/blob/v1.0.0/experimental-normalizer.json}{experimental normalizer prompt, digest, and decoding settings}. The \href{https://huggingface.co/collections/merileijona/exact-circuit-specialists-6b1697746ba099b8ab8328a0}{Hugging Face collection} contains the three models, the 272,000 final-continuation examples, and the public questions and raw predictions. The release notes record the sealed exact-format panel fingerprints. The Gemini-assisted pilot manifest has SHA-256 fingerprint
\begin{quote}
\small\texttt{f3476a54ad0de93855869d968514714cc2ef5232155f05df81c242d4a24610b9}
\end{quote}
The sealed cases, submissions, and case-level predictions are held in the private evaluator store.

\end{document}